\pdfoutput=1
\documentclass[cameraready,fleqn,10pt]{JLA_article}

\usepackage[english]{babel}
\usepackage{booktabs}%
\usepackage{multirow}
\usepackage{amsmath}
\usepackage{xcolor}
\usepackage{tikz}
\usetikzlibrary{arrows.meta,positioning,fit,calc}
\usepackage{pgfplots}
\pgfplotsset{compat=1.18}
\usepgfplotslibrary{groupplots}

\definecolor{cGemini}{HTML}{2A78D6}
\definecolor{cOpus}{HTML}{1BAF7A}
\definecolor{cGrok}{HTML}{C98500}
\definecolor{cTwoStage}{HTML}{EB6834}
\definecolor{cMissing}{HTML}{4A3AA7}
\definecolor{cMisassigned}{HTML}{E34948}
\definecolor{cLight}{HTML}{BDBDBD}
\definecolor{cDark}{HTML}{4D4D4D}

\hypersetup{colorlinks=true,
  urlcolor=blue,
  linkcolor=black,
  citecolor=black,
  pdftitle={Automated Rubric-Based Grading of Handwritten Programming Examinations with Multimodal LLMs},
  pdfauthor={Bedar Baksh Chowdhury, Khondker Bin Yamin, Md. Fahim Arefin}}
  
\PaperTitle{Automated Rubric-Based Grading of Handwritten Programming Examinations with Multimodal LLMs}

\Authors{Bedar Baksh Chowdhury\textsuperscript{1}, Khondker Bin Yamin\textsuperscript{2}, Md. Fahim Arefin\textsuperscript{3}}
\affiliation{\textsuperscript{1}Email: \href{mailto:bedarbaksh-2017314994@cs.du.ac.bd}{bedarbaksh-2017314994@cs.du.ac.bd} Address: Department of Computer Science and Engineering, University of Dhaka, Dhaka 1000, Bangladesh. ORCID iD: \url{https://orcid.org/0009-0005-8222-4618}}%
\affiliation{\textsuperscript{2}Email: \href{mailto:khondkerbin-2017514992@cs.du.ac.bd}{khondkerbin-2017514992@cs.du.ac.bd} Address: Department of Computer Science and Engineering, University of Dhaka, Dhaka 1000, Bangladesh. ORCID iD: \url{https://orcid.org/0009-0004-4266-2042}}
\affiliation{\textsuperscript{3}\textit{Corresponding author} Email: \href{mailto:fahim@cse.du.ac.bd}{fahim@cse.du.ac.bd} Address: Department of Computer Science and Engineering, University of Dhaka, Dhaka 1000, Bangladesh. ORCID iD: \url{https://orcid.org/0000-0002-3413-4774}}


\Submitted{}
\Accepted{}
\Published{}
\Volume{}
\Number{}
\Pages{}
\Doi{}

\Notesname{Notes for Practice}
\note{LLMs can grade code and short answers against rubrics, but on handwritten exams many errors stem from transcription rather than grading.}
\note{Multimodal LLMs evaluating directly from scanned script pages achieve strong alignment with human instructor marks.}
\note{A two-stage text-extraction pipeline omitted 13\% of response instances due to extraction faults, yet closely matched instructor marks on the processed subset.}
\note{LLMs serve as supportive grading assistants under human oversight rather than fully autonomous replacements for instructors.}

\Abstract{Handwritten examinations remain common in programming courses, but automated assessment and learning analytics largely assume typed responses. We examined how well large language models (LLMs) grade handwritten programming examinations against a detailed rubric, and where their errors arise. Forty-eight scripts from a first-year course were graded on 92 rubric criteria in two ways. Three multimodal LLMs (Gemini 3.8 Flash, Grok 4.6 and Claude Opus 5) graded the scanned pages directly, and a two-stage pipeline extracted the handwriting as text with LandingAI before Claude Opus 4.8 graded it. Grades were compared with the course instructor's. Direct grading agreed well to excellently with the instructor (ICC(A,1) = 0.81--0.995), but each model had its own systematic offset, from 2.8 marks below to 2.7 marks above the instructor on a 60-mark script. The two-stage pipeline agreed only moderately (ICC(A,1) = 0.56), mainly because 13\% of answers were missing from the extracted text or assigned to the wrong sub-question. Excluding these failures raised its agreement to 0.92. Unanimous model marks were within one mark of the instructor's in 99\% of cases, and disagreement between the pipelines identified extraction failures (AUC = 0.94). Evaluations of LLM grading should therefore report extraction and grading performance separately.}

\begin{document}
\maketitle
\thispagestyle{fancy}

\section{Introduction}
\label{sec:intro}

Growing enrollment in programming courses makes reliable, scalable assessment increasingly difficult. Automated graders reduce the workload by running programs against test cases or analyzing their code \autocite{messer2024, livaja2026}, but they suit answers that run correctly rather than answers that are partly correct, use a different but valid approach, or show reasoning instead of a finished program. Such answers are common in introductory courses and are the norm in handwritten examinations, which remain widely used and cannot be executed at all.

Large language models (LLMs) can read code and written explanations and apply rubrics that award partial credit \autocite{livaja2026, ELMERNISSI2026103144}. Most automated assessment and learning analytics systems, however, assume typed or structured responses \autocite{pers2026, caraeni2025, rosa2026}, whereas handwritten scripts contain code, calculations, diagrams, crossed-out attempts and answers written out of order. Earlier systems converted such pages to text with optical character recognition (OCR) before grading, so conversion errors carried through to the grade \autocite{pers2026}. Multimodal LLMs can now read scanned pages directly \autocite{pers2026}, but their performance is not yet consistent enough for autonomous grading \autocite{caraeni2025, rosa2026}, and recent work attributes most of their errors to transcription rather than to applying the rubric \autocite{levine2026}. Less is known about two-stage pipelines, in which answers must also be located on the page and assigned to the right question, and about how errors in that step affect agreement with instructors.

We study both approaches on 48 handwritten scripts from a first-year structured programming examination, graded against a rubric of 92 criteria across 24 sub-questions. In the \emph{direct pipeline}, three multimodal LLMs (Gemini, Grok and Opus~5) graded the scanned pages using zero-shot chain-of-thought prompting \autocite{kojima2022}. In the \emph{two-stage pipeline}, LandingAI extracted the handwriting as text, which Opus~4.8 then graded. Both pipelines received the questions, model answers and rubric but no worked examples, and were asked to return a mark for each criterion and a reason code for every deduction. We compared all grades with those of the course instructor and addressed three research questions. \textbf{RQ1:} How closely do multimodal LLMs agree with the instructor when grading the scanned pages directly? \textbf{RQ2:} Does separating extraction from grading change that agreement, and how much of the remaining error comes from extraction rather than from applying the rubric? \textbf{RQ3:} Do the models agree with one another, and does their disagreement indicate which answers need instructor review?

The paper makes three contributions. First, it compares direct and extraction-based grading of real handwritten scripts at the criterion level against an instructor's grades. Direct grading agreed well to excellently with the instructor, although each model had its own systematic offset, whereas the two-stage pipeline agreed only moderately. Second, it separates extraction failures from grading errors. For 13\% of sub-question answers, the extracted text was empty or belonged to a different sub-question. Once these structural failures are excluded, the two-stage pipeline's absolute agreement with the instructor rises from an intraclass correlation of 0.56 to 0.92. Third, it shows that agreement among models is a useful but imperfect signal of correct marks, that disagreement between the two pipelines locates most extraction failures, and that models differ markedly in whether they justify deductions as the rubric requires. For learning analytics, criterion-level marks with reasons could make handwritten examinations a usable source of evidence about student learning, provided the extraction step is checked.

Section~\ref{sec:background} reviews related work, Section~\ref{sec:methods} describes the study, Section~\ref{sec:results} reports the results, and Sections~\ref{sec:discussion} and~\ref{sec:conclusion} discuss them and conclude.
\section{Background and Related Work}
\label{sec:background}

\subsection{Automated Assessment in Computer Science Education}
\label{sec:bg-aat}

Early automated grading in computer science education relied on execution-based systems that compiled and tested student submissions against predefined test suites \autocite{livaja2026}. As courses grew, automated assessment tools expanded to include continuous integration and static analysis \autocite{ELMERNISSI2026103144}. Dynamic analysis via unit testing remains the primary method for checking functional correctness, while static techniques—including linters, complexity metrics, and abstract syntax tree (AST) comparisons—evaluate code quality, maintainability, and style \autocite{messer2024}. While traditional autograders scale efficiently, they depend on executable code and rigid submission structures \autocite{garcia2023, Barczak2023}. This focus favors constrained tasks, makes partial credit difficult for non-compiling submissions \autocite{Aldriye2019} or incomplete solutions, and excludes non-executable responses like pseudocode, hand-drawn diagrams, and written explanations. Machine learning methods have also been used to assess code quality and to support rubric-based partial credit
 \autocite{OEDA20263854, orr2021automaticassessmentdesignquality}. Models like CodeBERT \autocite{feng-etal-2020-codebert} and GraphCodeBERT \autocite{guo2021graphcodebertpretrainingcoderepresentations} perform semantic code comparison, error prediction, and program repair. However, these systems still depend on task-specific labeled data and struggle to apply fine-grained, rubric-based qualitative assessments \autocite{OEDA20263854}.

\subsection{LLMs for Short-Answer and Programming Assessment}
\label{sec:bg-llm}

LLMs have brought about a paradigm shift in automated educational assessment. LLM-based grading has reached substantial agreement with human graders on short-answer questions \autocite{henkel2023} but performs less consistently on essays \autocite{pei2025, mathew2026llmsgradeessayslike}. Researchers are also increasingly studying whether LLMs can grade student programs \autocite{ELMERNISSI2026103144}, that is, whether they can evaluate code logic, deliver targeted feedback and highlight conceptual misunderstandings.

The way an LLM is prompted has a considerable effect on its grading behavior \autocite{xie2024grade}. Prompts that simply ask for a grade can give some students more credit than warranted and others less than their instructors award \autocite{korthals2026, pinto2023}. One way to structure the evaluation is chain-of-thought (CoT) prompting \autocite{wei2022chain}, in which the model works through the relevant reasoning before producing its final grade \autocite{cohn2024}. Detailed rubrics generally improve agreement with instructors compared with reference answers alone \autocite{ELMERNISSI2026103144, zhang2024criterion}. In essay grading, for example, significant absolute agreement was obtained only when prompts included the full descriptors for each criterion \autocite{zhang2024criterion}. The benefit is not universal, however: fine-grained rubrics helped on complex operating-systems questions but reduced accuracy on simpler short-answer questions \autocite{xie2024grade}. Grades can depend on how much explanation an answer contains and can vary between evaluations of the same response \autocite{chiang2024}, and models sometimes follow rubric requirements too literally, penalizing valid approaches that the rubric did not anticipate \autocite{korthals2026}. Proposed remedies include multi-stage and multi-agent designs, self-consistency and human review \autocite{ELMERNISSI2026103144, korthals2026, xie2024grade}.

\subsection{Assessment of Handwritten Examinations}
\label{sec:bg-handwritten}

Most automated assessment research has dealt with typed code and digitally submitted answers. Handwritten examination scripts present additional challenges because the information contained in a response is not limited to its textual content \autocite{caraeni2025, pers2026}, and differences in handwriting and page layout further complicate automated interpretation.

Earlier systems for automated handwritten assessment generally separated text extraction from grading, so a recognition error, such as a misread symbol, could alter an answer before it was graded \autocite{pers2026}. Multimodal LLMs, or vision-language models, read scanned documents directly. On handwritten mathematics and engineering examinations, they can use solution keys and partial-credit rubrics but are not yet consistent enough for autonomous grading \autocite{caraeni2025, levine2026, pers2026}. Most grading errors of vision-capable LLMs on handwritten mathematics (87\% for the best model) have been attributed to transcription failures rather than to misapplication of the rubric \autocite{levine2026}, and criterion-level grading of handwritten examinations has been evaluated in outcome-based education, where rubric-specific calibration was needed \autocite{tonmoy2026}. Although LLM-assisted grading of handwritten computer science assessments has recently been studied \autocite{jared2026}, criterion-level grading of handwritten programming examinations, and the extraction errors of two-stage pipelines in this setting, remain largely unexplored.

\subsection{Human--AI Alignment, Self-Consistency and Selective Review}
\label{sec:bg-alignment}

The usefulness of an automated grading system ultimately depends on how closely its assessments correspond to those of qualified human instructors. LLM--human agreement close to human--human levels has been reported for literacy and conceptual science tasks \autocite{henkel2023, cohn2024}, but results are less consistent for open-ended programming tasks and handwritten STEM examinations \autocite{korthals2026, caraeni2025, pers2026}. A model may also assign different grades to the same response when the evaluation is repeated, which is problematic when all students should be assessed against the same criteria \autocite{chiang2024, korthals2026}. Self-consistency, that is, repeated sampling with majority voting \autocite{wang2023selfconsistency}, reduces this variation \autocite{korthals2026}, and disagreement between models can flag responses for instructor review \autocite{korthals2026}, although models may share errors.

Agreement with instructors is commonly measured with Pearson's $r$, the mean absolute error (MAE) \autocite{kim2026} and quadratic weighted kappa (QWK) \autocite{henkel2023}. Intraclass correlations further distinguish \emph{absolute agreement}, which is lowered by systematic differences in level, from \emph{consistency}, which is not \autocite{mcgraw1996forming, zhang2024criterion}.

\subsection{Research Gap}
\label{sec:bg-gap}

Prior work shows that LLMs can apply detailed rubrics, that multimodal LLMs can read handwritten pages, and that model agreement may help target human review. Recent studies have also begun to separate transcription errors from grading errors \autocite{levine2026} and to evaluate grading at the criterion level \autocite{tonmoy2026}. For handwritten programming examinations, three questions remain open. First, in two-stage pipelines, answers must also be located and assigned to the right question, yet the effect of such structural errors on agreement with instructors has not been measured separately from grading errors. Second, it is unclear whether LLM graders justify their deductions as a detailed rubric requires, which matters when marks are to serve as feedback. Third, it is unclear whether disagreement between models, or between pipelines, identifies the answers that need review, including those affected by extraction failures. The answers determine whether handwritten examinations can become a reliable source of data for learning analytics. We address these questions by comparing direct multimodal grading with a two-stage pipeline on 48 handwritten scripts and by separating extraction failures from criterion-level grading errors.
\section{Methods}
\label{sec:methods}

\subsection{Study Context and Data}
\label{sec:context}

The study uses the 2025 final examination of a first-year undergraduate course in structured programming at a public university. Permission to evaluate the anonymized examination scripts was granted by the academic committee of the authors' department. The examination carries a total of 60 marks and is structured around seven 12-mark questions (Table~\ref{tab:exam}). Questions 1--3, which make up Part~A, are compulsory, while Part~B requires students to answer any two questions from Questions 4--7. The examination covers several types of programming tasks, including short C programs, code tracing, output prediction, and written questions on programming concepts. All responses were completed by hand on paper. The analysis includes the examination scripts of 48 students for whom instructor-assigned marks were available. The students' handwritten scripts were scanned using a smartphone and the CamScanner application.
\begin{table*}[t]
\centering
\caption{Structure of the examination and the grading rubric. Criteria are the rubric items that are marked separately within each sub-question. The marks sum to 84 because students answer only two of the four Part~B questions; the examination is marked out of 60.}
\label{tab:exam}
\small
\begin{tabular}{@{}lp{0.52\textwidth}rrr@{}}
\toprule
Question & Main topics & Sub-questions & Marks & Criteria \\
\midrule
\multicolumn{5}{@{}l}{\textit{Part A (compulsory)}} \\
Q1 & Recursion, static variables, 2D arrays as parameters & 4 & 12 & 14 \\
Q2 & Strings, string manipulation, structures and pointers & 3 & 12 & 14 \\
Q3 & Sorting algorithms and their selection & 3 & 12 & 14 \\
\multicolumn{5}{@{}l}{\textit{Part B (any two)}} \\
Q4 & Pointer declarations, dynamic memory, pointer arithmetic & 3 & 12 & 13 \\
Q5 & Singly and doubly linked lists & 3 & 12 & 17 \\
Q6 & File input and output & 3 & 12 & 11 \\
Q7 & 2D arrays, macros, bitwise operators, struct and union sizes & 5 & 12 & 9 \\
\midrule
Total & & 24 & 84 & 92 \\
\bottomrule
\end{tabular}
\end{table*}

\paragraph{Grading rubric.} The course instructor, who also graded the scripts, prepared a detailed rubric together with model answers. The rubric divides the 24 sub-questions into 92 criteria worth between 0.5 and 2 marks each. For every criterion it states the evidence required for full credit and the conditions for partial or zero credit. Marks are awarded in steps of 0.5. The rubric also sets general rules: minor syntax and notation slips are ignored, the same mistake is not penalized twice, and later work that correctly builds on an earlier error receives credit (follow-through). Every deduction must be justified with one of nine reason codes (for example \textsc{Missing}, \textsc{Logic}, \textsc{Minor} or \textsc{NotAsked}), and no reason code may be given for a criterion that receives full marks. The model answers list accepted alternative solutions for each sub-question.

\paragraph{Instructor grades.} The instructor graded all scripts manually against the rubric and recorded a mark for each sub-question, a total for each question, and a total out of 60. The instructor recorded marks at the sub-question level, not per criterion. All comparisons with the instructor are therefore made at the sub-question level or above. For Part~B, the instructor entered marks only for the questions that counted toward the total.

\subsection{Grading Pipelines}
\label{sec:pipelines}

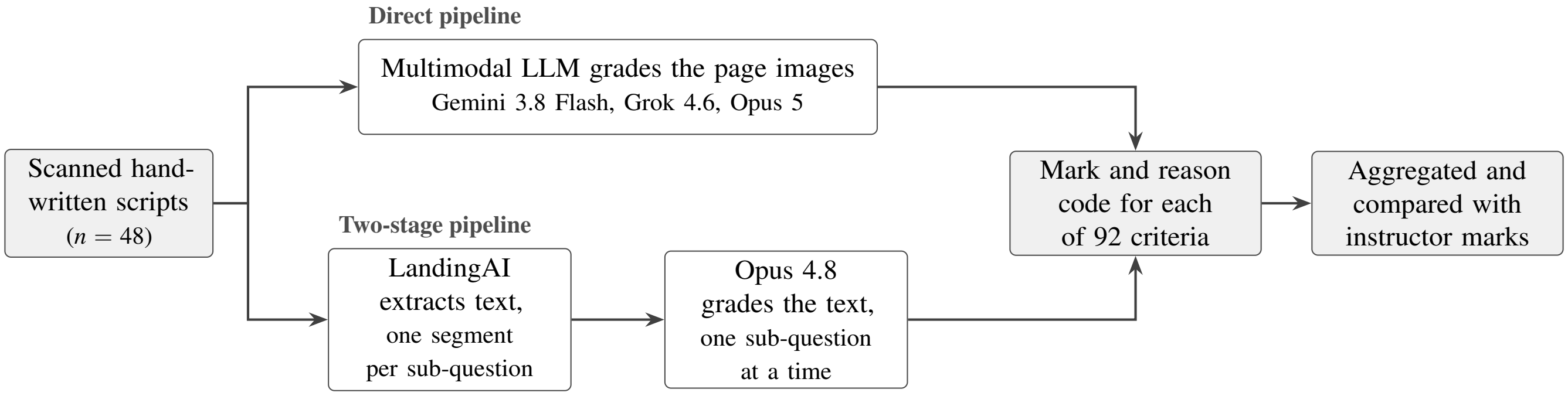
\begin{figure*}[t]
\centering
\resizebox{\textwidth}{!}{%
\begin{tikzpicture}[
  font=\small,
  box/.style={draw=black!70, rounded corners=2pt, align=center, minimum height=11mm, inner sep=3pt, fill=white, text width=#1},
  box/.default=26mm,
  io/.style={box=#1, fill=black!6},
  io/.default=26mm,
  arr/.style={-{Stealth[length=2.2mm]}, thick, black!75},
  lane/.style={font=\footnotesize\bfseries, anchor=south west, text=black!70},
]
\node[io=22mm] (scan) at (0,0) {Scanned handwritten scripts\\\footnotesize($n = 48$)};
\node[box=58mm] (direct) at (5.9,1.35) {Multimodal LLM grades the page images\\\footnotesize Gemini 3.8 Flash, Grok 4.6, Opus~5};
\node[box] (extract) at (3.95,-1.35) {LandingAI extracts text,\\\footnotesize one segment per sub-question};
\node[box] (grade2) at (7.85,-1.35) {Opus~4.8 grades the text,\\\footnotesize one sub-question at a time};
\node[io=27mm] (out) at (11.9,0) {Mark and reason code for each of 92 criteria};
\node[io=27mm] (inst) at (15.4,0) {Aggregated and compared with instructor marks};
\node[lane] at (direct.north west) {Direct pipeline};
\node[lane] at (extract.north west) {Two-stage pipeline};
\draw[arr] (scan.east) -- ++(4mm,0) |- (direct.west);
\draw[arr] (scan.east) -- ++(4mm,0) |- (extract.west);
\draw[arr] (extract) -- (grade2);
\draw[arr] (direct.east) -| (out.north);
\draw[arr] (grade2.east) -| (out.south);
\draw[arr] (out) -- (inst);
\end{tikzpicture}}
\caption{The two grading pipelines. In the direct pipeline, a multimodal LLM grades the scanned pages. In the two-stage pipeline, LandingAI first extracts the handwritten content as text, and Opus~4.8 grades that text. Both pipelines receive the same questions, model answers and rubric, and neither receives worked grading examples.}
\label{fig:pipelines}
\end{figure*}

We compared two ways of grading the scanned scripts with LLMs (Figure~\ref{fig:pipelines}). Both received the same examination questions, model answers, and rubric, and neither was given worked grading examples (zero-shot). Both returned a mark and, where marks were deducted, a reason code for each of the 92 criteria.

\paragraph{Direct pipeline.} Three multimodal LLMs graded the scanned scripts directly: Gemini 3.8 Flash, Grok 4.6 and Opus 5. Each model received the examination questions, the model answers, the rubric, and a student's script as a PDF. It was instructed to act as an expert examiner, to reason through each criterion before assigning a mark (zero-shot chain-of-thought), and to report the mark and reason code for every criterion.

\paragraph{Two-stage pipeline.} In the two-stage pipeline, LandingAI DPT 3 Pro converted each scanned script into JSON. Mathematical notation was represented in LaTeX, tables in HTML, crossed-out text with strikethrough, and unreadable content with markers such as \texttt{[ILLEGIBLE\_TEXT]}. The extracted JSON was organized into one segment per student and sub-question. Opus~4.8 then graded the extracted responses through an agentic workflow in Claude Cowork. Each of the 24 sub-questions was graded in a separate pass as an independent agent using its rubric criteria, a summary of the model answer and accepted alternatives, the general grading rules, and the extracted responses of all 48 students. Each pass returned a mark, reason code, credit-basis code where applicable, confidence rating, and brief justification for every student and criterion. It also verified that all outputs were complete, marks were multiples of 0.5 within the criterion maximum, and reason codes appeared only for deductions. The passes ran in parallel; two interrupted by service rate limits were restarted from the beginning. Beyond handwriting handling, the pipelines differ in Opus version and grading structure: the two-stage pipeline graded one sub-question across all students at a time, while the direct pipeline graded each student's complete script separately. These differences are discussed further in Section~\ref{sec:discussion}.%

\subsection{Score Aggregation}
\label{sec:aggregation}

For every grader, a sub-question mark is the sum of its criterion marks, and a question mark is the sum of its sub-question marks. Part~A is the sum of Questions 1--3. The rubric counts the first two Part~B questions a student attempted, in the order they appear in the script. In practice, the instructor counted the two highest-scoring Part~B questions for 47 of the 48 students; for the remaining student, the recorded total also included a third Part~B question worth 0.5 marks. To compare like with like, we computed every grader's total out of 60 in the same way as the instructor: Part~A plus the two highest-scoring Part~B questions according to that grader's own marks.

We analyzed agreement at three levels:
\begin{itemize}
  \item \emph{Script totals} out of 60 and \emph{Part~A totals} out of 36 ($n = 48$).
  \item \emph{Sub-question cells}: one student's mark for one sub-question. There are 784 cells for which the instructor recorded a mark: all ten Part~A sub-questions for every student (480 cells) and the 304 Part~B sub-questions the instructor graded.
  \item \emph{Criterion cells}: one student's mark for one criterion. Only the LLM graders produced criterion-level marks, so this level ($48 \times 92 = 4{,}416$ cells per grader) is used to check adherence to the rubric's output rules and to compare the graders with one another.
\end{itemize}

\subsection{Identification of Extraction Failures}
\label{sec:failures-method}

To distinguish extraction errors from grading disagreements, we identified sub-question cells where the two-stage grader did not receive the student's answer. We considered two types. A \emph{missing extraction} is a cell with empty extracted text even though the instructor awarded marks for an answer on the script. A \emph{misassigned extraction} contains an answer belonging to another sub-question, such as the explanation of \texttt{strlen} from Q2(a) appearing under Q2(b).

We first flagged cells where the two-stage grader assigned 0 but the instructor awarded more than 0. Empty flagged cells were classified as missing extractions, while those coded \textsc{NotAsked} were classified as misassigned extractions. We then reviewed the remaining flagged cells, as well as cells where the grader awarded marks but the instructor did not, against the question paper. A cell was reclassified as misassigned when its text answered a different sub-question. Cells containing only the printed question or a one-line fragment, despite the instructor awarding substantial marks, were classified as probable partial extractions. These were excluded from the main failure analysis and were only considered in a sensitivity check.

\subsection{Analysis}
\label{sec:analysis}

\paragraph{Agreement with the instructor (RQ1, RQ2).} For script and Part~A totals, we report the mean signed difference from the instructor (bias), the 95\% limits of agreement \autocite{MARTINBLAND1986307}, that is, the bias $\pm 1.96$ standard deviations of the differences, the mean absolute difference (MAE), and Pearson's $r$. We also report two intraclass correlation coefficients \autocite{mcgraw1996forming}: ICC(A,1), a two-way model of absolute agreement for single raters, which is affected by systematic differences in grading level, and ICC(C,1), a two-way consistency model that ignores such differences. Thus, a gap between the two indicates that a grader ranks students similarly to the instructor but consistently assigns higher or lower marks. ICC values are interpreted as poor ($< 0.50$), moderate ($0.50$--$0.75$), good ($0.75$--$0.90$), or excellent ($> 0.90$) \autocite{koo2016guideline}. Bias was tested using a paired $t$-test and reported with its 95\% confidence interval, with Cohen's $d_z$ (mean difference divided by the standard deviation of the differences) as the effect size. For sub-question cells, we report the percentages of exact matches and of differences within 0.5 and 1 mark, along with the MAE and Pearson's $r$.

\paragraph{Effect of extraction failures (RQ2).} We recomputed the agreement between the two-stage pipeline and the instructor after excluding the extraction-failure cells. Totals were summed over the retained cells for both graders, so they measure agreement on the content the grader actually received rather than official examination totals. As a control, we repeated the exclusion for the three direct models. Because these models read the scanned pages, excluding the same cells should change their agreement little if the excluded cells are not simply harder to grade.

\paragraph{Adherence to the rubric's output rules.} For each LLM grader we checked every criterion cell for four properties: the mark is a multiple of 0.5; it lies between 0 and the criterion maximum; a deduction carries a valid reason code; and a full-mark award carries no reason code.

\paragraph{Agreement between models and selective review (RQ3).} We computed Pearson correlations between the script totals of all graders. To test whether disagreement among the direct models identifies the answers that need instructor review, we defined, for each sub-question cell, the consensus mark as the median of the three models' marks and the spread as the difference between the highest and lowest of them. A cell was counted as a grading error if the consensus differed from the instructor's mark by at least 1 mark. We evaluated spread as a review trigger using the area under the ROC curve (AUC) and report, for thresholds from 0.5 to 3 marks, the share of cells that would be sent for review and the share of errors that would be caught. Because Gemini's marks were very close to the instructor's, we repeated the analysis with Opus and Grok only, taking their mean as the consensus. Finally, we evaluated the absolute difference between the two-stage mark and the direct-model consensus as a detector of the 103 extraction-failure cells, using the same AUC and threshold analysis.

All analyses were run in Python~3.11 with pingouin~0.7.0 for the intraclass correlations and their 95\% confidence intervals, SciPy for the $t$-tests and scikit-learn for the ROC analysis.

\subsection{Ethical Considerations}
\label{sec:ethics}

Ethical approval was obtained from the relevant department to conduct the evaluation of the anonymized examination scripts. Students were identified only by examination roll numbers during the analysis, and no roll numbers or other identifiers are disclosed in this paper. The grades generated by the LLMs were used solely for research purposes and had no impact on students' official examination results.

\section{Results}
\label{sec:results}

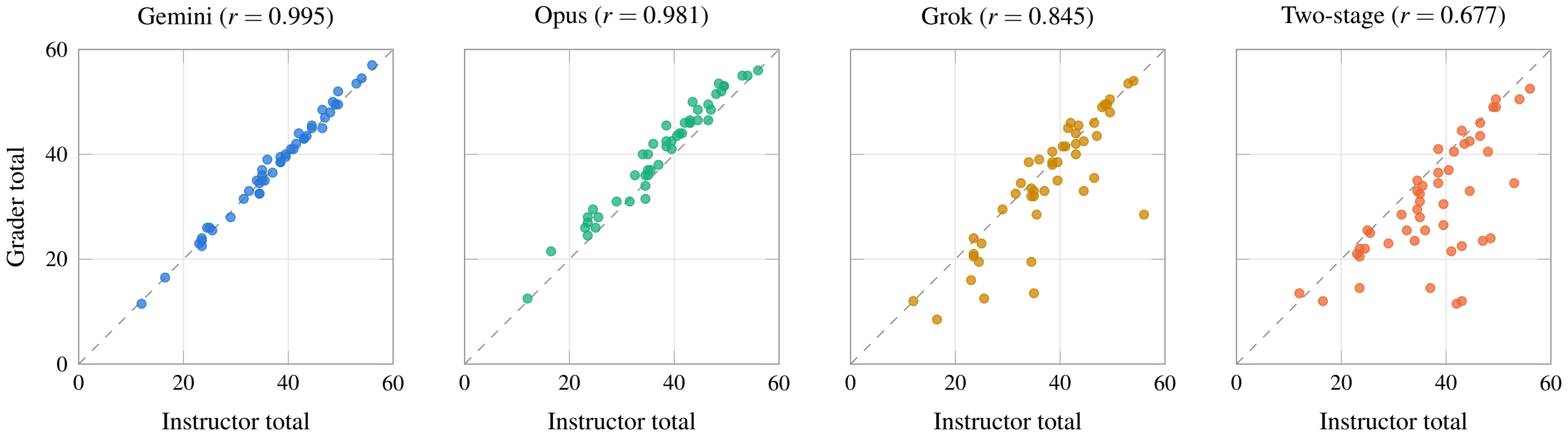
\begin{figure*}[t]
\centering
\begin{tikzpicture}
\begin{groupplot}[
  group style={group size=4 by 1, horizontal sep=8mm, y descriptions at=edge left},
  width=0.29\textwidth, height=0.29\textwidth,
  xmin=0, xmax=60, ymin=0, ymax=60,
  xtick={0,20,40,60}, ytick={0,20,40,60},
  xlabel={Instructor total}, ylabel={Grader total},
  tick label style={font=\scriptsize}, label style={font=\footnotesize},
  title style={font=\footnotesize, yshift=-1mm},
  grid=major, grid style={black!10},
  axis line style={black!40}, tick style={black!40},
]
\nextgroupplot[title={Gemini ($r = 0.995$)}]
  \addplot[black!45, dashed, domain=0:60] {x};
  \addplot[only marks, mark=*, mark size=1.4pt, color=cGemini, fill opacity=0.75, draw opacity=0.9] coordinates {(23,23) (54,54.5) (25,26) (46.5,48.5) (23.5,24) (35,36) (49.5,49.5) (49.5,52) (25.5,25.5) (46.5,45) (39.5,40) (16.5,16.5) (56,57) (53,53.5) (35,37) (24.5,26) (23.5,22.5) (43,43) (38.5,39.5) (41.5,42) (44.5,45.5) (29,28) (44.5,45) (35.5,35) (34.5,32.5) (38.5,38.5) (48.5,50) (42,44) (36,39) (38.5,38.5) (37,36.5) (43,43) (49,49.5) (41,41) (39.5,39.5) (34.5,34.5) (12,11.5) (35,35) (47,47) (48,48) (23.5,23.5) (31.5,31.5) (40.5,41) (32.5,33) (34,35) (34.5,32.5) (43,43) (43.5,43.5)};
\nextgroupplot[title={Opus ($r = 0.981$)}]
  \addplot[black!45, dashed, domain=0:60] {x};
  \addplot[only marks, mark=*, mark size=1.4pt, color=cOpus, fill opacity=0.75, draw opacity=0.9] coordinates {(23,26) (54,55) (25,26) (46.5,49.5) (23.5,28) (35,37) (49.5,53) (49.5,53) (25.5,28) (46.5,46.5) (39.5,42.5) (16.5,21.5) (56,56) (53,55) (35,40) (24.5,29.5) (23.5,27) (43,46) (38.5,45.5) (41.5,44) (44.5,46.5) (29,31) (44.5,48.5) (35.5,37) (34.5,31.5) (38.5,41.5) (48.5,53.5) (42,46) (36,42) (38.5,42.5) (37,38) (43,46.5) (49,52) (41,44) (39.5,41) (34.5,36) (12,12.5) (35,36) (47,48.5) (48,51.5) (23.5,24.5) (31.5,31) (40.5,43.5) (32.5,36) (34,40) (34.5,34) (43,46) (43.5,50)};
\nextgroupplot[title={Grok ($r = 0.845$)}]
  \addplot[black!45, dashed, domain=0:60] {x};
  \addplot[only marks, mark=*, mark size=1.4pt, color=cGrok, fill opacity=0.75, draw opacity=0.9] coordinates {(23,16) (54,54) (25,23) (46.5,46) (23.5,24) (35,13.5) (49.5,48) (49.5,50.5) (25.5,12.5) (46.5,35.5) (39.5,35) (16.5,8.5) (56,28.5) (53,53.5) (35,32) (24.5,19.5) (23.5,20.5) (43,44) (38.5,40.5) (41.5,45) (44.5,33) (29,29.5) (44.5,42.5) (35.5,28.5) (34.5,33.5) (38.5,38) (48.5,49.5) (42,46) (36,39) (38.5,38.5) (37,33) (43,40) (49,49.5) (41,41.5) (39.5,38.5) (34.5,32) (12,12) (35,33) (47,43.5) (48,49) (23.5,21) (31.5,32.5) (40.5,41.5) (32.5,34.5) (34,38.5) (34.5,19.5) (43,42) (43.5,45.5)};
\nextgroupplot[title={Two-stage ($r = 0.677$)}]
  \addplot[black!45, dashed, domain=0:60] {x};
  \addplot[only marks, mark=*, mark size=1.4pt, color=cTwoStage, fill opacity=0.75, draw opacity=0.9] coordinates {(23,21) (54,50.5) (25,25.5) (46.5,46) (23.5,22) (35,32.5) (49.5,50.5) (49.5,49) (25.5,25) (46.5,43.5) (39.5,30.5) (16.5,12) (56,52.5) (53,34.5) (35,28) (24.5,22) (23.5,14.5) (43,22.5) (38.5,41) (41.5,40.5) (44.5,33) (29,23) (44.5,42.5) (35.5,34) (34.5,29.5) (38.5,34.5) (48.5,24) (42,11.5) (36,25.5) (38.5,36.5) (37,14.5) (43,12) (49,49) (41,21.5) (39.5,26.5) (34.5,35) (12,13.5) (35,31) (47,23.5) (48,40.5) (23.5,20.5) (31.5,28.5) (40.5,37) (32.5,25.5) (34,23.5) (34.5,33) (43,44.5) (43.5,42)};
\end{groupplot}
\end{tikzpicture}
\caption{Script totals awarded by each grader against the instructor's totals (out of 60; $n = 48$ per panel). The dashed line marks perfect agreement; points below it are scripts the grader marked lower than the instructor.}
\label{fig:scatter}
\end{figure*}

The instructor's totals had a mean of 37.7 out of 60 ($SD = 9.9$, median 38.5, range 12--56). For Part~A the mean was 23.8 out of 36 ($SD = 6.0$). Table~\ref{tab:agreement} summarizes how closely each LLM grader agreed with the instructor, and Figure~\ref{fig:scatter} plots every script.

\begin{table*}[t]
\centering
\caption{Agreement with the instructor on script totals ($n = 48$). Bias is the grader's mean minus the instructor's mean; negative values mean the grader awarded fewer marks. LoA: 95\% limits of agreement. MAE: mean absolute difference. ICC(A,1): absolute agreement; ICC(C,1): consistency. Brackets give 95\% confidence intervals.}
\label{tab:agreement}
\small
\begin{tabular}{@{}llrrrrrll@{}}
\toprule
 & Grader & Mean & Bias & LoA & MAE & $r$ & ICC(A,1) & ICC(C,1) \\
\midrule
\multirow{5}{*}{\shortstack[l]{Total\\(of 60)}}
 & Instructor   & 37.70 & --       & --                & --   & --    & --                   & -- \\
 & Gemini 3.8 Flash     & 38.03 & $+0.33$ [$+0.04$, $+0.62$]  & $-1.6$ to $2.3$   & 0.71 & 0.995 & 0.995 [0.99, 1.00]   & 0.995 [0.99, 1.00] \\
 & Opus 5        & 40.42 & $+2.72$ [$+2.15$, $+3.29$]  & $-1.2$ to $6.6$   & 2.89 & 0.981 & 0.946 [0.34, 0.99]   & 0.980 [0.97, 0.99] \\
 & Grok 4.6        & 34.90 & $-2.80$ [$-4.63$, $-0.98$]  & $-15.1$ to $9.5$  & 4.03 & 0.845 & 0.809 [0.65, 0.90]   & 0.833 [0.72, 0.90] \\
 & Two-stage    & 30.81 & $-6.89$ [$-9.39$, $-4.39$]  & $-23.7$ to $10.0$ & 7.20 & 0.677 & 0.557 [0.13, 0.78]   & 0.671 [0.48, 0.80] \\
\midrule
\multirow{5}{*}{\shortstack[l]{Part A\\(of 36)}}
 & Instructor   & 23.76 & --       & --                & --   & --    & --                   & -- \\
 & Gemini 3.8 Flash      & 23.73 & $-0.03$ [$-0.22$, $+0.16$]  & $-1.3$ to $1.2$   & 0.43 & 0.995 & 0.994 [0.99, 1.00]   & 0.994 [0.99, 1.00] \\
 & Opus 5        & 25.04 & $+1.28$ [$+0.95$, $+1.61$]  & $-0.9$ to $3.5$   & 1.43 & 0.982 & 0.961 [0.63, 0.99]   & 0.982 [0.97, 0.99] \\
 & Grok 4.6        & 22.19 & $-1.57$ [$-2.59$, $-0.56$]  & $-8.4$ to $5.3$   & 2.26 & 0.878 & 0.842 [0.70, 0.91]   & 0.863 [0.77, 0.92] \\
 & Two-stage    & 19.48 & $-4.28$ [$-5.89$, $-2.67$]  & $-15.2$ to $6.6$  & 4.68 & 0.650 & 0.532 [0.12, 0.75]   & 0.641 [0.44, 0.78] \\
\bottomrule
\end{tabular}
\end{table*}

\subsection{Direct Grading from Scanned Pages (RQ1)}
\label{sec:rq1}

All three models that graded the scanned pages directly reached good to excellent absolute agreement with the instructor, judged by their point estimates, but they differed in how close they came and in the direction of their errors.

Gemini came closest. Its totals differed from the instructor's by 0.71 marks on average, all 48 scripts were within 3 marks, and both intraclass correlations were 0.995. Gemini awarded slightly more than the instructor, by 0.33 marks per script ($t(47) = 2.29$, $p = .026$, $d_z = 0.33$, 95\% CI [$+0.04$, $+0.62$]). This agreement is unusually close: Gemini matched the instructor's total exactly for 18 of the 48 scripts and the sub-question mark in 81\% of cells.

Opus ranked the scripts almost exactly as the instructor did ($r = 0.981$, ICC(C,1) $= 0.980$) but awarded consistently more marks: 2.72 more per script on average ($t(47) = 9.53$, $p < .001$, $d_z = 1.38$, 95\% CI [$+2.15$, $+3.29$]). Its limits of agreement ($-1.2$ to $6.6$) lie almost entirely above zero. Because of this offset, absolute agreement was lower than consistency (ICC(A,1) $= 0.946$, with a wide confidence interval), and only 62.5\% of Opus totals were within 3 marks of the instructor's despite the high correlation.

Grok awarded fewer marks than the instructor, 2.80 per script ($t(47) = -3.09$, $p = .003$, $d_z = -0.45$, 95\% CI [$-4.63$, $-0.98$]), and its errors varied much more from script to script. Its limits of agreement range from $-15.1$ to $9.5$, and Figure~\ref{fig:scatter} shows several scripts that Grok marked far below the instructor. Its absolute agreement was still good (ICC(A,1) $= 0.809$), although the confidence interval extends into the moderate range (0.65 to 0.90). The same order of Gemini, Opus, then Grok held for Part~A alone, where the models could not differ in their choice of Part~B questions (Table~\ref{tab:agreement}). When choosing which two Part~B questions to count, Gemini and Opus selected the same questions as the instructor for all 48 scripts and Grok for 44.

Table~\ref{tab:cells} shows the same pattern for individual sub-question marks. Gemini gave exactly the instructor's mark in 81.0\% of the 784 sub-question cells and was within 0.5 marks in 96.8\%. Opus matched in 64.5\% of cells, and its errors were mostly small (90.3\% within 0.5 marks). Grok matched in only 45.7\% of cells. Across questions (Table~\ref{tab:perquestion}), all three models had their largest errors in Q6 on file input and output. Q6 was answered by only a few students (30 cells), and Opus was especially lenient there (+0.63 marks per sub-question).

\begin{table}[t]
\centering
\caption{Agreement with the instructor on sub-question marks (784 cells: all Part~A sub-questions and the Part~B sub-questions the instructor graded). Bias and MAE are in marks per sub-question.}
\label{tab:cells}
\small
\setlength{\tabcolsep}{4pt}
\begin{tabular}{@{}lrrrrrr@{}}
\toprule
Grader & Exact & $\le 0.5$ & $\le 1$ & Bias & MAE & $r$ \\
\midrule
Gemini    & 81.0\% & 96.8\% & 99.5\% & $+0.02$ & 0.11 & 0.980 \\
Opus      & 64.5\% & 90.3\% & 98.1\% & $+0.17$ & 0.24 & 0.954 \\
Grok      & 45.7\% & 75.6\% & 88.4\% & $-0.17$ & 0.53 & 0.805 \\
Two-stage & 52.0\% & 74.1\% & 83.7\% & $-0.42$ & 0.62 & 0.726 \\
\bottomrule
\end{tabular}
\end{table}

\begin{table}[t]
\centering
\caption{Mean absolute difference from the instructor per answered sub-question, by question. The number of sub-question cells is given below each question.}
\label{tab:perquestion}
\small
\begin{tabular}{@{}lrrrrrrr@{}}
\toprule
 & Q1 & Q2 & Q3 & Q4 & Q5 & Q6 & Q7 \\
\textit{cells} & \textit{192} & \textit{144} & \textit{144} & \textit{82} & \textit{124} & \textit{30} & \textit{68} \\
\midrule
Gemini    & 0.08 & 0.11 & 0.09 & 0.23 & 0.10 & 0.38 & 0.02 \\
Opus      & 0.17 & 0.22 & 0.22 & 0.46 & 0.21 & 0.67 & 0.11 \\
Grok      & 0.37 & 0.60 & 0.46 & 0.72 & 0.54 & 1.03 & 0.50 \\
Two-stage & 0.52 & 0.61 & 0.58 & 0.49 & 0.90 & 0.80 & 0.51 \\
\bottomrule
\end{tabular}
\end{table}

\subsection{Adherence to the Rubric's Output Rules}
\label{sec:adherence}

The rubric asks for marks in steps of 0.5, a reason code for every deduction, and no code at full marks. Table~\ref{tab:adherence} shows how well each grader followed these rules across its 4,416 criterion cells. Every grader gave marks in steps of 0.5, and only Grok exceeded a criterion maximum, in four cells, each time awarding 1 mark on a 0.5-mark criterion. Gemini followed all rules without exception, and Opus left 13 of its 2,281 deductions without a reason code. Grok gave no reason code for 1,458 of its 2,535 deductions (57.5\%). Almost all of these (1,441) were zero marks, and for 1,284 of them the two-stage grader or Gemini gave the code \textsc{Missing}, meaning the student had not answered the criterion. In these cases Grok's mark was plausible, but the explanation the rubric requires was absent. The two-stage grader followed all rules, but this is by construction, because each grading pass checked its own output before returning it (Section~\ref{sec:pipelines}).

\begin{table}[t]
\centering
\caption{Adherence to the rubric's output rules, per grader (4,416 criterion cells each). The two-stage grader checked its own output against these rules before returning it.}
\label{tab:adherence}
\small
\setlength{\tabcolsep}{4pt}
\begin{tabular}{@{}p{0.34\linewidth}rrrr@{}}
\toprule
Rule & Gemini & Opus & Grok & Two-stage \\
\midrule
Mark is a multiple of 0.5                & 100\%  & 100\%  & 100\%  & 100\% \\
Mark within the criterion maximum        & 100\%  & 100\%  & 99.9\% & 100\% \\
Deduction has a reason code              & 100\%  & 99.4\% & 42.5\% & 100\% \\
Full marks without a reason code         & 100\%  & 99.8\% & 96.1\% & 100\% \\
\bottomrule
\end{tabular}
\end{table}

\subsection{The Two-Stage Pipeline and Extraction Failures (RQ2)}
\label{sec:rq2}

The two-stage pipeline agreed with the instructor only moderately (ICC(A,1) $= 0.557$, $r = 0.677$; Table~\ref{tab:agreement}) and awarded 6.89 fewer marks per script ($t(47) = -5.54$, $p < .001$, $d_z = -0.80$). Its totals were lower than the instructor's for 41 of the 48 scripts.

\paragraph{Extent of extraction failures.} We identified 103 extraction failures among the 784 sub-question cells (13.1\%). In 50 cells the extracted text was empty, and in 53 cells it contained the answer to a different sub-question. Together, these cells carried 240 of the instructor's marks: 97.5 in missing extractions and 142.5 in misassigned ones. The first, rule-based step found 87 failures. Reviewing the remaining cells found 16 more, all misassigned: in 15, the grader had coded the unrelated answer as \textsc{Missing} rather than \textsc{NotAsked}, and in one, it had credited the answer under the wrong sub-question. Of the cells in which the two-stage grader gave 0 but the instructor gave marks, only 7 were genuine grading disagreements; three further cells were classified as probable partial extractions.

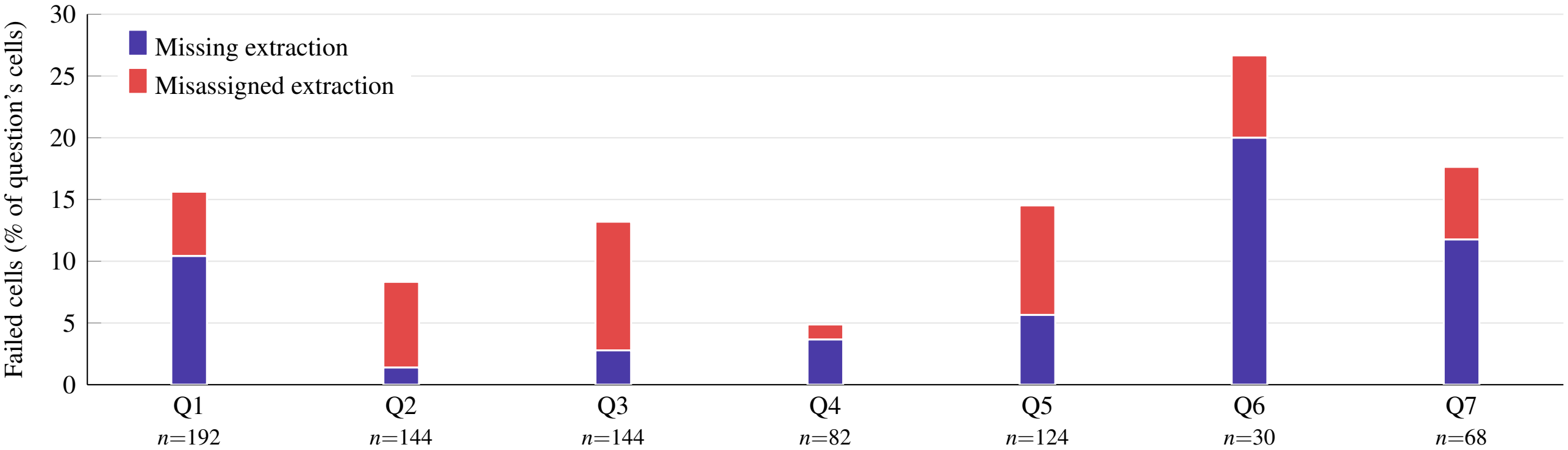
\begin{figure}[t]
\centering
\begin{tikzpicture}
\begin{axis}[
  ybar stacked, bar width=11pt,
  width=\linewidth, height=5.6cm,
  ymin=0, ymax=30, ytick={0,5,10,15,20,25,30},
  ylabel={Failed cells (\% of question's cells)},
  symbolic x coords={Q1,Q2,Q3,Q4,Q5,Q6,Q7}, xtick=data,
  xticklabels={Q1\\\scriptsize $n{=}192$, Q2\\\scriptsize $n{=}144$, Q3\\\scriptsize $n{=}144$, Q4\\\scriptsize $n{=}82$, Q5\\\scriptsize $n{=}124$, Q6\\\scriptsize $n{=}30$, Q7\\\scriptsize $n{=}68$},
  xticklabel style={align=center, font=\footnotesize},
  tick label style={font=\footnotesize}, label style={font=\footnotesize},
  legend style={font=\footnotesize, draw=none, at={(0.02,0.98)}, anchor=north west, legend columns=1},
  legend cell align=left,
  ymajorgrids, grid style={black!10}, axis x line*=bottom, axis y line*=left,
  enlarge x limits=0.08,
]
\addplot[fill=cMissing, draw=white, line width=0.6pt] coordinates {(Q1,10.42) (Q2,1.39) (Q3,2.78) (Q4,3.66) (Q5,5.65) (Q6,20.00) (Q7,11.76)};
\addplot[fill=cMisassigned, draw=white, line width=0.6pt] coordinates {(Q1,5.21) (Q2,6.94) (Q3,10.42) (Q4,1.22) (Q5,8.87) (Q6,6.67) (Q7,5.88)};
\legend{Missing extraction, Misassigned extraction}
\end{axis}
\end{tikzpicture}
\caption{Extraction failures in the two-stage pipeline, as a percentage of each question's sub-question cells. $n$ is the number of cells in which the instructor recorded a mark.}
\label{fig:failures}
\end{figure}

Failures affected 34 of the 48 scripts, but they were concentrated. Eight scripts accounted for 56 of the 103 failed cells, and one script had 12. Figure~\ref{fig:failures} shows the failure rate by question.%

The criterion-level marks show the same effect from the other side. The two-stage grader coded 256 criterion cells \textsc{NotAsked} because the text it received answered a different question. None of the three direct-image models assigned \textsc{NotAsked} to any of these cells, and between 44\% and 48\% of them received full marks from the direct models. The direct models read the whole page, so they found each answer where the student had written it.

\paragraph{Agreement after excluding failures.} Table~\ref{tab:exclusion} reports agreement with the extraction failures excluded. Excluding the 103 failures raised absolute agreement from ICC(A,1) $= 0.557$ to $0.924$ and consistency to ICC(C,1) $= 0.936$, both in the excellent range. The mean absolute difference per script fell from 7.21 to 2.72 marks, and at the sub-question level the MAE fell from 0.62 to 0.36. Excluding the three probable partial extractions as well changed little (ICC(A,1) $= 0.944$).

\begin{table*}[t]
\centering
\caption{Agreement between the two-stage pipeline and the instructor with and without extraction failures. Student totals are summed over the retained cells for both graders ($n = 48$). Brackets give 95\% confidence intervals.}
\label{tab:exclusion}
\small
\setlength{\tabcolsep}{4.5pt}
\begin{tabular}{@{}lrrrrrrll@{}}
\toprule
 & & \multicolumn{2}{c}{Sub-question cells} & \multicolumn{5}{c}{Student totals over retained cells} \\
\cmidrule(lr){3-4}\cmidrule(l){5-9}
Cells included & Cells & MAE & $r$ & Bias & MAE & $r$ & ICC(A,1) & ICC(C,1) \\
\midrule
All cells                                        & 784 & 0.615 & 0.726 & $-6.89$ & 7.20 & 0.677 & 0.557 [0.13, 0.78] & 0.671 [0.48, 0.80] \\
Excl.\ rule-based failures (87) & 697 & 0.400 & 0.853 & $-2.66$ & 3.36 & 0.903 & 0.880 [0.73, 0.94] & 0.903 [0.83, 0.94] \\
Excl.\ all failures (103) & 681 & 0.355 & 0.883 & $-1.91$ & 2.72 & 0.936 & 0.924 [0.84, 0.96] & 0.936 [0.89, 0.96] \\
\quad and probable partial (106) & 678 & 0.343 & 0.892 & $-1.72$ & 2.53 & 0.954 & 0.944 [0.87, 0.97] & 0.954 [0.92, 0.97] \\
\bottomrule
\end{tabular}
\end{table*}

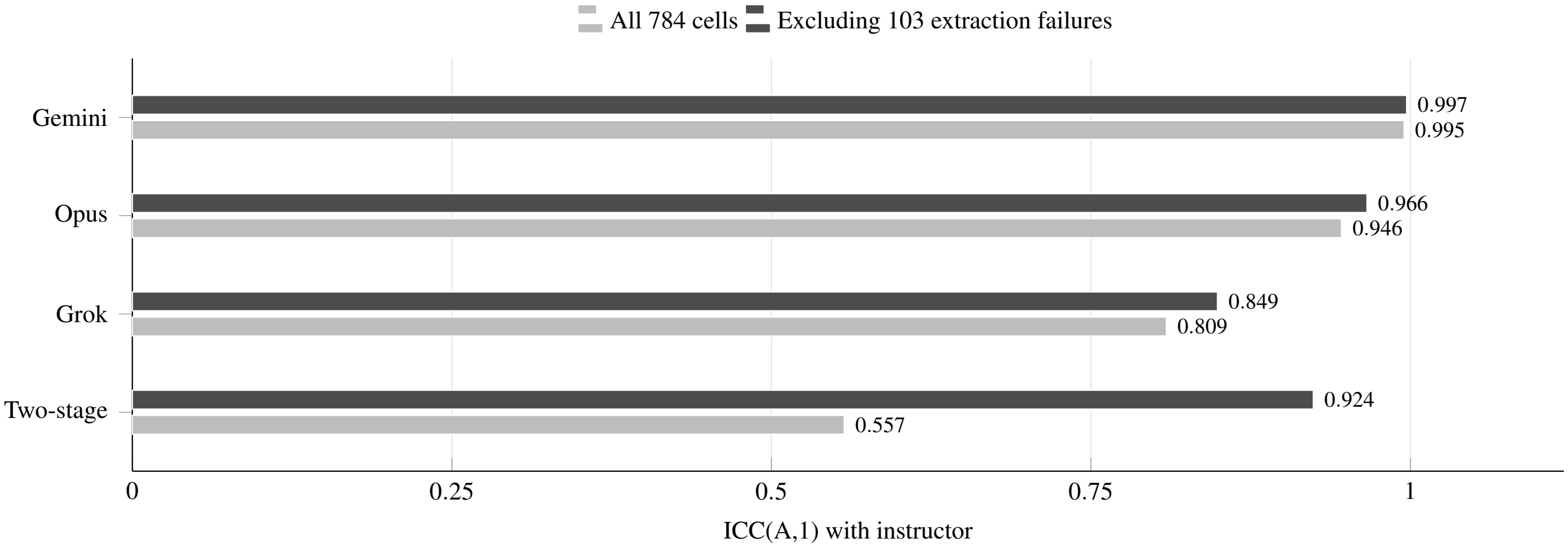
\begin{figure}[t]
\centering
\begin{tikzpicture}
\begin{axis}[
  xbar, bar width=6pt,
  width=\linewidth, height=6.2cm,
  xmin=0, xmax=1.12, xtick={0,0.25,0.5,0.75,1},
  xticklabel style={/pgf/number format/fixed, /pgf/number format/precision=2},
  xlabel={ICC(A,1) with instructor},
  symbolic y coords={Two-stage,Grok,Opus,Gemini}, ytick=data, y dir=normal,
  tick label style={font=\footnotesize}, label style={font=\footnotesize},
  nodes near coords, nodes near coords align={horizontal},
  nodes near coords style={font=\scriptsize, /pgf/number format/fixed, /pgf/number format/precision=3, /pgf/number format/fixed zerofill},
  legend style={font=\footnotesize, draw=none, at={(0.5,1.03)}, anchor=south, legend columns=2},
  xmajorgrids, grid style={black!10}, axis x line*=bottom, axis y line*=left,
  enlarge y limits=0.2,
]
\addplot[fill=cLight, draw=white] coordinates {(0.995,Gemini) (0.946,Opus) (0.809,Grok) (0.557,Two-stage)};
\addplot[fill=cDark, draw=white] coordinates {(0.997,Gemini) (0.966,Opus) (0.849,Grok) (0.924,Two-stage)};
\legend{All 784 cells, Excluding 103 extraction failures}
\end{axis}
\end{tikzpicture}
\caption{Absolute agreement with the instructor before and after excluding the extraction-failure cells, for all four graders. Totals are summed over the same cells for the grader and the instructor. Only the two-stage pipeline, which relies on the extracted text, changes substantially.}
\label{fig:control}
\end{figure}

The improvement is specific to the two-stage pipeline (Figure~\ref{fig:control}). When the same 103 cells were excluded for the direct-image models, their agreement changed by at most 0.04: Gemini from 0.995 to 0.997, Opus from 0.946 to 0.966 and Grok from 0.809 to 0.849. The excluded cells were therefore not simply the hardest answers to grade. Once the failures are excluded, the two-stage pipeline agreed with the instructor more closely than Grok and less closely than Opus and Gemini.

A smaller difference remained after the failures were excluded. On the content it received, the two-stage pipeline still awarded 1.91 fewer marks per script than the instructor (limits of agreement $-9.8$ to $5.9$; $t(47) = -3.30$, $p = .002$, $d_z = -0.48$). This residual strictness was largest in Q5 on linked lists, at $-0.44$ marks per sub-question; in the other questions it ranged from $-0.19$ to $+0.25$.

\subsection{Agreement between Models and Selective Review (RQ3)}
\label{sec:rq3}

Table~\ref{tab:corr} shows the correlations between the script totals of all graders. The three direct-image models correlated highly with one another ($r = 0.851$ to $0.987$) and with the instructor. The two-stage pipeline correlated less with every other grader ($r = 0.505$ to $0.677$). High correlation did not imply the same marks, however. Gemini and Opus correlated at $r = 0.987$, yet Opus awarded 2.39 more marks per script on average.

\begin{table}[t]
\centering
\caption{Pearson correlations between the script totals of all graders ($n = 48$).}
\label{tab:corr}
\small
\begin{tabular}{@{}lrrrr@{}}
\toprule
 & Instructor & Gemini & Opus & Grok \\
\midrule
Gemini    & 0.995 &       &       &       \\
Opus      & 0.981 & 0.987 &       &       \\
Grok      & 0.845 & 0.851 & 0.868 &       \\
Two-stage & 0.677 & 0.670 & 0.651 & 0.505 \\
\bottomrule
\end{tabular}
\end{table}

\begin{figure}[t]
\centering
\begin{tikzpicture}
\begin{axis}[
  width=\linewidth, height=6.4cm,
  xmin=0, xmax=100, ymin=0, ymax=100,
  xtick={0,20,40,60,80,100}, ytick={0,20,40,60,80,100},
  xlabel={Sub-question cells sent for review (\%)},
  ylabel={Cells of interest caught (\%)},
  tick label style={font=\footnotesize}, label style={font=\footnotesize},
  legend style={font=\footnotesize, draw=none, at={(0.5,-0.22)}, anchor=north, legend columns=1},
  legend cell align=left,
  grid=major, grid style={black!10}, axis x line*=bottom, axis y line*=left,
]
\addplot[black!35, dotted, thick, domain=0:100] {x};
\addlegendentry{Random selection}
\addplot[cDark, thick, mark=square*, mark size=1.6pt] coordinates {(0.3,1.9) (2.8,20.4) (6.1,37.9) (8.3,47.6) (13.3,70.9) (17.3,80.6) (26.4,92.2) (47.3,98.1) (100,100)};
\addlegendentry{Two-stage vs.\ direct $\rightarrow$ extraction failures}
\addplot[cGemini, thick, mark=*, mark size=1.6pt] coordinates {(0,0) (1.1,0) (3.3,0) (5.7,10.0) (9.8,20.0) (16.2,37.5) (28.7,60.0) (60.2,92.5) (100,100)};
\addlegendentry{Spread of direct models $\rightarrow$ grading errors}
\node[font=\scriptsize, anchor=south east] at (axis cs:26.4,93.5) {$\ge 1$ mark};
\node[font=\scriptsize, anchor=north west] at (axis cs:29.5,59) {$\ge 1$ mark};
\end{axis}
\end{tikzpicture}
\caption{Review load against the share of cells of interest caught, for different disagreement thresholds. Squares: cells flagged when the two-stage mark differs from the direct-model consensus, evaluated against the 103 extraction failures. Circles: cells flagged by the spread among the three direct models, evaluated against the 40 cells where their consensus differs from the instructor by at least 1 mark. Points further to the upper left are better; the dotted line is random selection.}
\label{fig:review}
\end{figure}
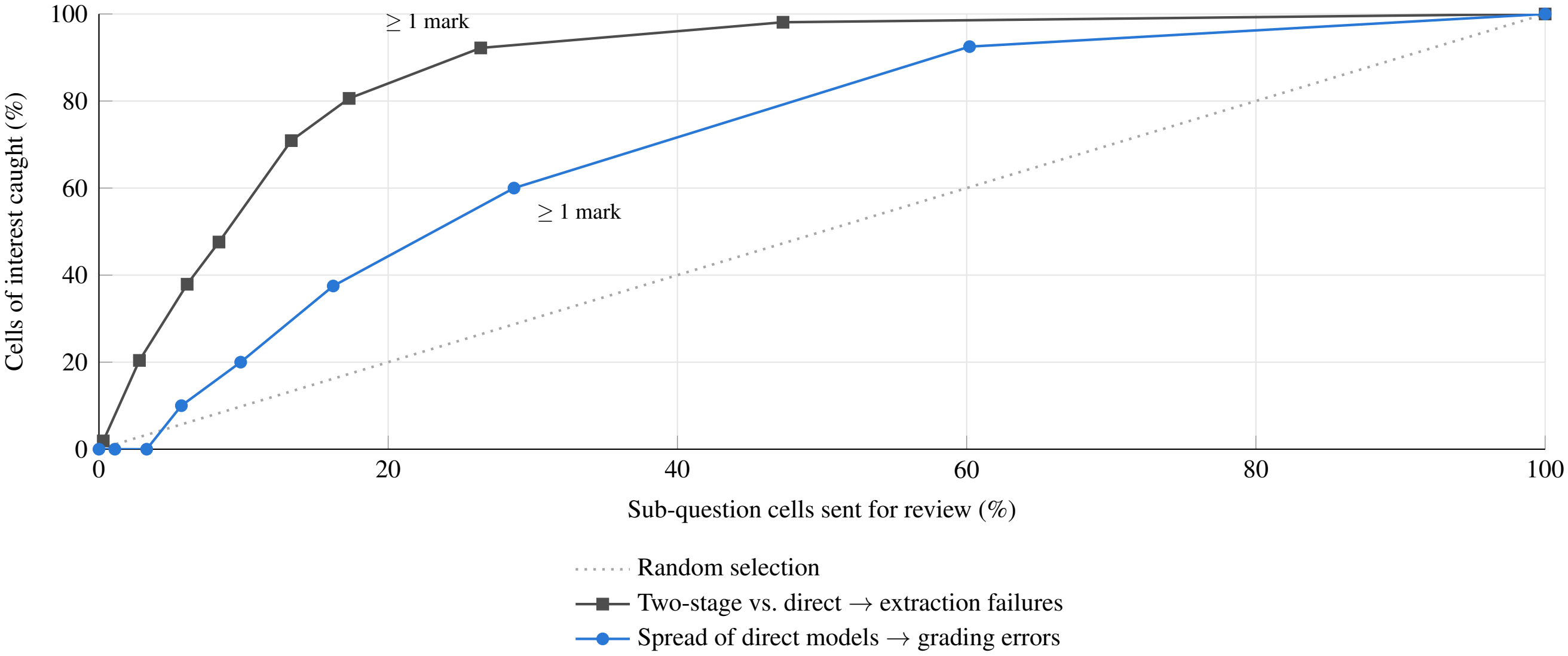

\paragraph{Model disagreement as a review signal.} Across the 784 sub-question cells, the consensus of the three direct-image models (their median mark) differed from the instructor's mark by at least 1 mark in 40 cells (5.1\%). All three models gave the same mark in 312 cells (39.8\%). The consensus was wrong in only 3 of these cells (1.0\%), compared with 37 of the 472 cells (7.8\%) where the models disagreed. The spread between the highest and lowest model mark separated correct from incorrect consensus marks moderately well (AUC $= 0.72$). Figure~\ref{fig:review} shows the trade-off between the share of cells sent for review and the share of errors caught. Sending every cell with any disagreement to the instructor (a spread of at least 0.5 marks) would mean reviewing 60.2\% of cells and would catch 92.5\% of the errors. Reviewing only cells with a spread of at least 1 mark would halve the review load to 28.7\% of cells but catch only 60.0\% of the errors.

Because Gemini's marks were very close to the instructor's, we repeated the analysis without it. Opus and Grok gave the same mark in 379 cells (48.3\%). Their shared mark was at least 1 mark from the instructor's in 14 of these cells (3.7\%), compared with 68 of the 405 cells (16.8\%) where they disagreed (AUC $= 0.80$). Agreement between models was therefore a useful but imperfect sign that a mark was correct, with or without Gemini.

\paragraph{Detecting extraction failures.} Disagreement between the two pipelines was a much stronger signal for extraction failures. The absolute difference between the two-stage mark and the direct-model consensus identified the failure cells with an AUC of 0.94. Flagging cells where the two differed by at least 1 mark would send 26.4\% of cells for review and catch 92.2\% of the failures; at least 2 marks would send 13.3\% and catch 70.9\% (Figure~\ref{fig:review}).

\section{Discussion}
\label{sec:discussion}

This study compared two ways of using LLMs to grade handwritten programming examinations against a detailed, criterion-level rubric. Grading directly from the scanned pages agreed closely with the instructor for two of the three models, and well for the third (RQ1). The two-stage pipeline, in which LandingAI first extracted the handwriting as text, agreed only moderately. Most of its shortfall came from answers that the extraction step lost or attached to the wrong sub-question, not from the way the grading model applied the rubric (RQ2). When models agreed with one another, their marks were very likely to be correct, and disagreement between the two pipelines reliably located extraction failures (RQ3).

\subsection{Where the Errors Come From}
\label{sec:disc-errors}

The central finding concerns the source of error in the two-stage pipeline. Its totals were on average 6.9 marks below the instructor's, and at face value this suggests that the grading model under-marks severely. Of these 6.9 marks, however, 5.0 were lost in cells where the grading model never received the student's answer: the extracted text was empty or contained the answer to a different sub-question. On the content it did receive, the pipeline's absolute agreement with the instructor was excellent (ICC(A,1) $= 0.924$; Table~\ref{tab:exclusion}), between that of Grok and Opus in the direct pipeline. Excluding the same cells barely changed the agreement of the direct-image models (Figure~\ref{fig:control}), which confirms that these were not simply the hardest answers to grade.

These failures differ from the recognition errors that motivated earlier work on OCR-based assessment, in which a misread symbol or word changes an answer before it is graded (Section~\ref{sec:background}). Here the text was usually extracted well enough to be graded, but it was not found, or it was assigned to the wrong part of the examination. We call these structural errors. Handwritten scripts make them likely, because students answer questions out of order, continue answers on later pages and label their answers inconsistently. In one script, the text assigned to Q2(a) began with the student's own heading ``Answer to the question no.~03''. Splitting a script into sub-questions is therefore an inference in its own right, and in our data it was the weakest step of the pipeline. Our findings are consistent with work attributing most errors of vision-capable LLMs grading handwritten mathematics to transcription rather than to rubric application \autocite{levine2026}. 

Structural errors are also difficult to notice. Given the text of a different question's answer, the grading model behaved correctly: it found no evidence for the criteria it had been asked to assess and awarded no marks. Its reason codes pointed to the problem in most cases, since it coded 256 criterion cells as \textsc{NotAsked}. But it also coded 15 misassigned answers as \textsc{Missing}, so reason codes alone are not a reliable detector. The consequence for evaluation is that studies of two-stage pipelines should report extraction and grading performance separately. Without this separation, our pipeline would have been judged a moderate grader (ICC(A,1) $= 0.557$) when its grading was in fact excellent and its extraction was the limiting factor.

The direct pipeline avoids structural errors because the model sees the whole page and can locate an answer wherever it was written. The trade-off is transparency. A two-stage pipeline produces an intermediate text that can be inspected and corrected, whereas the direct pipeline's reading of the page is visible only through the marks and reasons it returns.

\subsection{Agreement, Consistency and Systematic Bias}
\label{sec:disc-bias}

For every grader except Gemini 3.8 Flash, consistency with the instructor was higher than absolute agreement, as has also been found for essay grading \autocite{zhang2024criterion}; for Gemini the two were equal. The gap between the two measures shows how much of a grader's error is a systematic offset rather than noise. In the essay study, the LLM awarded lower grades than trained examiners. In our data, the direction of the offset depended on the model. Opus 5 awarded 2.7 marks more than the instructor per script, Grok 4.6 awarded 2.8 marks fewer, and the two-stage pipeline 1.9 marks fewer on the content it received. Gemini's offset was 0.3 marks. A general tendency of LLMs to under-grade is therefore not supported here. Each model appears to have its own leniency, which has to be measured rather than assumed.

The Opus 5 result shows why absolute agreement is the right measure when LLM marks are used as grades. Opus ranked the scripts almost exactly as the instructor did ($r = 0.981$), yet it awarded more marks for 43 of the 48 scripts, and only 62.5\% of its totals were within 3 marks of the instructor's. For feedback or for tracking progress over time, the uses recommended in earlier work \autocite{zhang2024criterion}, such an offset matters little. For summative grades, it would change students' results. Because the Opus offset was fairly stable (the standard deviation of its differences was 2.0 marks), it could in principle be corrected with a small instructor-graded calibration sample. Grok's errors were far less predictable, with limits of agreement spanning almost 25 marks, and could not be corrected in this way.

The residual strictness of the two-stage pipeline was concentrated in Q5 on linked lists ($-0.44$ marks per sub-question). The rubric for this question contains several detailed conditions, for example on handling the head of the list and returning early after a deletion. One possible explanation is that the grading model applied these conditions more literally than the instructor, a tendency noted in earlier work (Section~\ref{sec:background}). We did not test this directly. Grading one sub-question across all students at a time, similar to batched grading \autocite{xie2024grade}, may also have contributed. It encourages a uniform standard within a question, but not necessarily the standard the instructor applied.

\subsection{Following the Rubric's Rules}
\label{sec:disc-adherence}

Detailed rubrics ask graders to do more than assign a mark. Ours required a reason code for every deduction, and the models differed in whether they complied. Gemini followed every rule, and Opus nearly every rule, but Grok gave no reason for 57.5\% of its deductions (Table~\ref{tab:adherence}). Most of these were zeros on unanswered criteria, so Grok's marks were usually plausible even where its reasons were absent. For learning analytics, however, the reasons are often the most useful output. They distinguish a missing answer from a logical error or a minor slip, and this distinction is what allows marks to be turned into feedback on students' misconceptions. A model with accurate marks but no reasons is therefore less useful than its agreement statistics suggest.%

\subsection{Model Agreement as a Basis for Selective Review}
\label{sec:disc-review}

Cross-model agreement is often proposed as a way to decide which LLM marks can be trusted (Section~\ref{sec:background}). Our results support this idea, with qualifications. When all three direct-image models gave the same mark, which happened for 40\% of sub-question answers, the mark was within 1 mark of the instructor's in 99\% of cases. Accepting these unanimous marks and reviewing the rest would reduce the review load by 40\% while catching 92.5\% of the consensus errors (Figure~\ref{fig:review}). The reduction is useful but modest: the instructor would still review 60\% of answers. Using the size of the disagreement to prioritize review was less effective (AUC $= 0.72$, or $0.80$ without Gemini), and reviewing only the larger disagreements missed many errors.

Two qualifications apply. First, high correlation between models is not the same as agreement. Gemini and Opus correlated at $r = 0.987$, yet Opus awarded 2.4 more marks per script. A review trigger should therefore compare the marks themselves rather than rely on correlation. Second, models can share errors: in three cells, all three models agreed with one another but not with the instructor. With only 40 consensus errors in total, our estimates of how many errors a given threshold catches are also imprecise.

Disagreement between the two pipelines proved to be a much stronger signal. The difference between the two-stage mark and the direct-model consensus identified extraction failures with an AUC of 0.94. Reviewing the 26\% of sub-question answers where the two differed by at least 1 mark would have caught 92\% of the failures. This suggests a practical design in which a direct-image model runs alongside a two-stage pipeline as an independent check. The two-stage pipeline provides inspectable text and grading at scale, and the direct model catches answers that the extraction step lost. More generally, it is the combination of graders with different weaknesses, not simply several graders, that makes disagreement informative.

\subsection{Implications for Learning Analytics}
\label{sec:disc-la}

Handwritten examinations remain common in university teaching but rarely enter learning analytics, because the evidence they contain is not available as data. Criterion-level marks with reason codes, produced for every student, could change this. They would show, for example, which rubric criteria a cohort most often fails and whether failures stem from missing answers, logical errors or minor slips. Instructors could then use this information to revise teaching and to target feedback.

Our results show that the quality of such data depends on the extraction step, and that extraction errors are not spread evenly. Eight of the 48 scripts accounted for more than half of the failed cells. For the two most affected scripts, the two-stage pipeline's total was about 30 marks below the instructor's. Analytics built on these data would therefore misrepresent some students far more than others. If certain ways of writing an examination, such as answering out of order or continuing answers on later pages, are more common among particular groups of students, the errors could also be systematically unfair. We could not test this with our data, but it should be examined before extracted examination data are used for decisions about individual students. At a minimum, any analysis based on extracted handwriting should report how many answers were missing or misassigned.

\subsection{Implications for Stakeholders}
\label{sec:disc-stakeholders}

For \emph{instructors}, the results suggest that LLMs can take over part of the work of grading handwritten examinations, but not replace the instructor's judgment. The best-performing configurations came close to the instructor's marks, yet every model showed a systematic offset or occasional large errors. Instructors should check a sample of LLM marks against their own before relying on them, review answers on which models disagree, and verify that every answer was assigned to the right question when a two-stage pipeline is used.

For \emph{students}, the main risk is losing marks for reasons unrelated to their work. In the two-stage pipeline, the two students most affected by extraction failures would have lost almost three-quarters of the marks the instructor awarded them. Any use of LLM grading for assessed work therefore needs a review process and a clear route for students to query their marks. Criterion-level reason codes support this, because they show which part of an answer lost marks and why.

For \emph{developers} of grading tools, our findings argue for making the assignment of answers to questions visible and correctable. Extraction tools should record where each answer was found and how confident the assignment is. They should also allow instructors to reassign an answer before grading, and they should report unassigned text instead of discarding it.

\subsection{Limitations}
\label{sec:limitations}

Several limitations qualify these findings. The study covers one examination in one course at one institution, with 48 scripts. The questions combine C code with written explanations in English. Results may differ for other subjects, question types, languages and handwriting styles.

The reference grades came from a single instructor, and no scripts were second-marked. We therefore cannot say how closely two human markers would have agreed, which would provide a natural benchmark for the LLM results. Agreement with the instructor is also not the same as correctness, since the instructor may have made errors of their own. The instructor graded at the sub-question level, so we could not compare the criterion-level marks with a human reference.

The comparison between pipelines is not fully controlled. The two pipelines used different versions of Opus (Opus~5 for direct grading, Opus~4.8 for the two-stage pipeline). The two-stage pipeline also graded one sub-question across all students at a time, with automatic checks of its output, whereas the direct pipeline graded each script separately. Some of the difference between the pipelines may therefore reflect the model version or the grading procedure rather than the handling of handwriting. Each model graded each script once, so we could not assess how consistent the models are across repeated runs.

The two-stage pipeline used a single extraction tool, LandingAI DPT~3~Pro. Other extraction tools, or the same tool configured to segment scripts by the students' own question headings, may fail at different rates, so our failure rates should not be read as general properties of two-stage pipelines.

Future work could second-mark a subset of scripts, compare extracted text with reference transcriptions, and test selective review on another examination. A comparison using the same grading model in both pipelines would help isolate the effect of extraction.
\section{Conclusion}
\label{sec:conclusion}

We evaluated how well LLMs grade handwritten programming examinations against a detailed rubric, using 48 scripts from a first-year examination graded on 92 criteria. We compared two approaches: three multimodal models that graded the scanned pages directly, and a two-stage pipeline that first extracted the handwriting as text and then graded that text. Three findings stand out.

First, grading directly from the page agreed well to excellently with the instructor, with absolute agreement on script totals between 0.81 and 0.995. Each model, however, had its own systematic offset, ranging from 2.8 marks below to 2.7 marks above the instructor per script. LLM marks should therefore be checked against an instructor-graded sample before they are used as grades.

Second, the weak link in the two-stage pipeline was extraction, not grading. For 13\% of the answers, the extracted text was empty or belonged to a different sub-question, and these failures accounted for about three-quarters of the pipeline's shortfall. On the answers it did receive, the pipeline agreed with the instructor excellently, with absolute agreement of 0.92.

Third, disagreement between graders is informative when the graders have different weaknesses. When all three direct-image models gave the same mark, that mark was almost always within 1 mark of the instructor's. Disagreement between the two pipelines located 92\% of the extraction failures while flagging about a quarter of all answers for review.

The main contribution of this paper is to separate extraction failures from grading errors in the evaluation of LLM grading of handwritten work. Answers that are lost or assigned to the wrong question are easy to overlook, because the grading model behaves correctly on the input it receives. Unless these failures are measured, a capable grader can appear to be a poor one. We recommend that studies and deployments of two-stage pipelines report extraction performance explicitly and verify that every answer is assigned to the right question. We also recommend that an instructor reviews the answers on which graders disagree. With these safeguards, criterion-level marks with reasons could turn handwritten examinations, which have so far been largely out of reach for learning analytics, into a usable source of evidence about student learning.

\printbibliography

@article{ELMERNISSI2026103144,
  author  = {{EL Mernissi}, Abderazzak and Lakrami, Fatima and Toumi, Hicham},
  title   = {{A comparative analytical study of {LLM}-based automated grading in programming education}},
  journal = {Social Sciences \& Humanities Open},
  year    = {2026},
  volume  = {14},
  pages   = {103144},
  doi     = {10.1016/j.ssaho.2026.103144}
}

@article{Barczak2023,
  author    = {Barczak, Andre L. C. and Mathrani, Anuradha and Han, Binglan and Reyes, Napoleon H.},
  title     = {Automated assessment system for programming courses: a case study for teaching data structures and algorithms},
  journal   = {Educational Technology Research and Development},
  year      = {2023},
  month     = dec,
  volume    = {71},
  number    = {6},
  pages     = {2365--2388},
  doi       = {10.1007/s11423-023-10277-2},
  url       = {https://doi.org/10.1007/s11423-023-10277-2},
  issn      = {1556-6501}
}

@inproceedings{garcia2023,
  author    = {Garc{\'i}a-Magari{\~n}o, Iv{\'a}n and Pita, Isabel and Arroyo, Javier and Fern{\'a}ndez, Marta L{\'o}pez and Bravo-Agapito, Javier and Segura, Clara and Gilaberte, Raquel Lacuesta},
  title     = {{UnitJudge}: A novel online automatic correction system for long programming practices by means of unit tests},
  booktitle = {2023 10th International and the 16th National Conference on E-Learning and E-Teaching (ICeLeT)},
  year      = {2023},
  pages     = {1--5},
  doi       = {10.1109/ICeLeT58996.2023.10139865}
}

@article{livaja2026,
  author  = {Livaja Mu{\v{s}}ac, Petra and Naki{\'c}, Jelena and Sovi{\'c} Kr{\v{z}}i{\'c}, Ana},
  title   = {{Automatic Assessment Tools for Grading Coding Assignments: A Systematic Literature Review}},
  journal = {Applied Sciences},
  year    = {2026},
  volume  = {16},
  number  = {11},
  pages   = {5658},
  doi     = {10.3390/app16115658}
}

@article{messer2024,
  author  = {Messer, Marcus and Brown, Neil C. C. and K{\"o}lling, Michael and Shi, Miaojing},
  title   = {Automated grading and feedback tools for programming education: A systematic review},
  journal = {ACM Transactions on Computing Education},
  year    = {2024},
  volume  = {24},
  number  = {1},
  pages   = {10:1--10:43},
  doi     = {10.1145/3636515}
}

@article{Aldriye2019,
  author  = {Aldriye, Hussam and Alkhalaf, Asma and Alkhalaf, Muath},
  title   = {Automated grading systems for programming assignments: A literature review},
  journal = {International Journal of Advanced Computer Science and Applications},
  year    = {2019},
  volume  = {10},
  number  = {3},
  pages   = {215--222},
  doi     = {10.14569/IJACSA.2019.0100328}
}

@inproceedings{feng-etal-2020-codebert,
  author    = {Feng, Zhangyin and Guo, Daya and Tang, Duyu and Duan, Nan and Feng, Xiaocheng and Gong, Ming and Shou, Linjun and Qin, Bing and Liu, Ting and Jiang, Daxin and Zhou, Ming},
  title     = {{CodeBERT}: A pre-trained model for programming and natural languages},
  booktitle = {Findings of the Association for Computational Linguistics: EMNLP 2020},
  year      = {2020},
  pages     = {1536--1547},
  publisher = {Association for Computational Linguistics},
  doi       = {10.18653/v1/2020.findings-emnlp.139}
}

@inproceedings{guo2021graphcodebertpretrainingcoderepresentations,
  author    = {Guo, Daya and Ren, Shuo and Lu, Shuai and Feng, Zhangyin and Tang, Duyu and Liu, Shujie and Zhou, Long and Duan, Nan and Svyatkovskiy, Alexey and Fu, Shengyu and Tufano, Michele and Deng, Shao Kun and Clement, Colin and Drain, Dawn and Sundaresan, Neel and Yin, Jian and Jiang, Daxin and Zhou, Ming},
  title     = {{GraphCodeBERT}: Pre-training code representations with data flow},
  booktitle = {International Conference on Learning Representations},
  year      = {2021},
  doi       = {10.48550/arXiv.2009.08366},
  note      = {arXiv:2009.08366}
}

@misc{orr2021automaticassessmentdesignquality,
  author        = {Orr, J. Walker and Russell, Nathaniel},
  title         = {Automatic assessment of the design quality of {Python} programs with personalized feedback},
  year          = {2021},
  eprint        = {2106.01399},
  archivePrefix = {arXiv},
  primaryClass  = {cs.SE},
  doi           = {10.48550/arXiv.2106.01399}
}

@article{OEDA20263854,
title = {A Data-Centric Framework for Automated Partial-Credit Grading: Rubric-Guided Anchor-Based Data Augmentation},
journal = {Procedia Computer Science},
volume = {292},
pages = {3854-3863},
year = {2026},
note = {30th International Conference on Knowledge Based and Intelligent Information and Engineering Systems},
issn = {1877-0509},
doi = {10.1016/j.procs.2026.09.460},
author = {Shinichi Oeda and Ryosei Hoshi}
}

@article{mcgraw1996forming,
  author  = {McGraw, Kenneth O. and Wong, Seok P.},
  title   = {Forming inferences about some intraclass correlation coefficients},
  journal = {Psychological Methods},
  year    = {1996},
  volume  = {1},
  number  = {1},
  pages   = {30--46},
  doi     = {10.1037/1082-989X.1.1.30}
}

@article{koo2016guideline,
  author  = {Koo, Terry K. and Li, Mae Y.},
  title   = {A guideline of selecting and reporting intraclass correlation coefficients for reliability research},
  journal = {Journal of Chiropractic Medicine},
  year    = {2016},
  volume  = {15},
  number  = {2},
  pages   = {155--163},
  doi     = {10.1016/j.jcm.2016.02.012}
}

@article{MARTINBLAND1986307,
  author  = {Bland, J. Martin and Altman, Douglas G.},
  title   = {Statistical methods for assessing agreement between two methods of clinical measurement},
  journal = {The Lancet},
  year    = {1986},
  volume  = {327},
  number  = {8476},
  pages   = {307--310},
  doi     = {10.1016/S0140-6736(86)90837-8}
}

@article{zhang2024criterion,
  author  = {Zhang, Da-Wei and Boey, Melissa and Tan, Yan Yu and Jia, Alexis Hoh Sheng},
  title   = {Evaluating large language models for criterion-based grading from agreement to consistency},
  journal = {npj Science of Learning},
  year    = {2024},
  volume  = {9},
  pages   = {79},
  doi     = {10.1038/s41539-024-00291-1}
}

@inproceedings{xie2024grade,
  author    = {Xie, Wenjing and Niu, Juxin and Xue, Chun Jason and Guan, Nan},
  title     = {Grade like a human: Rethinking automated assessment with large language models},
  booktitle = {Proceedings of the International Conference on Research in Adaptive and Convergent Systems (RACS '25)},
  year      = {2025},
  pages     = {1--8},
  publisher = {Association for Computing Machinery},
  address   = {New York, NY, USA},
  doi       = {10.1145/3769002.3769962},
  note      = {Preprint: arXiv:2405.19694}
}

@inproceedings{chiang2024,
  author    = {Chiang, Cheng-Han and Chen, Wei-Chih and Kuan, Chun-Yi and Yang, Chienchou and Lee, Hung-yi},
  title     = {Large language model as an assignment evaluator: Insights, feedback, and challenges in a 1000+ student course},
  booktitle = {Proceedings of the 2024 Conference on Empirical Methods in Natural Language Processing},
  year      = {2024},
  pages     = {2489--2513},
  publisher = {Association for Computational Linguistics},
  doi       = {10.18653/v1/2024.emnlp-main.146}
}

@article{korthals2026,
  author  = {Korthals, Luke and Akrong, Emma and Geller, Gali and Rosenbusch, Hannes and Grasman, Raoul and Visser, Ingmar},
  title   = {Towards reliable {LLM} grading through self-consistency and selective human review: Higher accuracy, less work},
  journal = {Machine Learning and Knowledge Extraction},
  year    = {2026},
  volume  = {8},
  number  = {3},
  pages   = {74},
  doi     = {10.3390/make8030074}
}

@misc{pers2026,
  author        = {Per{\v{s}}, Janez and Muhovi{\v{c}}, Jon and Ko{\v{s}}ir, Andrej and Murovec, Bo{\v{s}}tjan},
  title         = {Grading handwritten engineering exams with multimodal large language models},
  year          = {2026},
  eprint        = {2601.00730},
  archivePrefix = {arXiv},
  doi           = {10.48550/arXiv.2601.00730},
  primaryClass  = {cs.CV}
}

@misc{caraeni2025,
      title={Evaluating {GPT-4} at Grading Handwritten Solutions in Math Exams}, 
      author={Adriana Caraeni and Alexander Scarlatos and Andrew Lan},
      year={2024},
      eprint={2411.05231},
      archivePrefix={arXiv},
      primaryClass={cs.CY},
      doi       = {10.48550/arXiv.2411.05231}
}

@inproceedings{levine2026,
  author    = {Levine, Jacob and Aenlle, Miguel and Zilles, Craig and West, Matthew and Silva, Mariana},
  title     = {Automated grading of handwritten mathematics using vision-capable {LLMs}},
  booktitle = {Artificial Intelligence in Education {AIED 2026}},
  editor    = {Blanchard, Emmanuel G. and Chen, Guanliang and Chi, Min and Isotani, Seiji},
  series    = {Lecture Notes in Artificial Intelligence},
  volume    = {16582},
  year      = {2026},
  pages     = {627--636},
  publisher = {Springer},
  doi       = {10.1007/978-3-032-29755-6_51}
}

@misc{tonmoy2026,
  author        = {Tonmoy, Asif Hasan and Ahmed, Saad and Syfullah, Md Khalid and Alam, S. M. Jahangir},
  title         = {Vision-language models for criterion-level grading of handwritten examinations in outcome-based education},
  year          = {2026},
  eprint        = {2609.14284},
  archivePrefix = {arXiv},
  note          = {arXiv: 2609.14284},
  doi           = {10.48550/arXiv.2609.14284}
}

@inproceedings{pinto2023,
author = {Pinto, Gustavo and Cardoso-Pereira, Isadora and Monteiro, Danilo and Lucena, Danilo and Souza, Alberto and Gama, Kiev},
title = {{Large Language Models for Education: Grading Open-Ended Questions Using ChatGPT}},
year = {2023},
isbn = {9798400707872},
publisher = {Association for Computing Machinery},
address = {New York, NY, USA},
url = {https://doi.org/10.1145/3613372.3614197},
doi = {10.1145/3613372.3614197},
booktitle = {Proceedings of the XXXVII Brazilian Symposium on Software Engineering},
pages = {293–302},
numpages = {10},
location = {Campo Grande, Brazil},
series = {SBES '23}
}

@article{henkel2023,
  author  = {Henkel, Owen and Hills, Libby and Roberts, Bill and McGrane, Joshua},
  title   = {{Can LLMs grade open response reading comprehension questions? An empirical study using the ROARs dataset}},
  journal = {International Journal of Artificial Intelligence in Education},
  year    = {2025},
  volume  = {35},
  number  = {2},
  pages   = {651--676},
  doi     = {10.1007/s40593-024-00431-z},
  note    = {Preprint: arXiv:2310.18373}
}

@inproceedings{cohn2024,
  author    = {Cohn, Clayton and Hutchins, Nicole and Le, Tuan and Biswas, Gautam},
  title     = {{A Chain-of-Thought Prompting Approach with LLMs for Evaluating Students' Formative Assessment Responses in Science}},
  booktitle = {Proceedings of the AAAI Conference on Artificial Intelligence},
  year      = {2024},
  volume    = {38},
  number    = {21},
  pages     = {23182--23190},
  doi       = {10.1609/aaai.v38i21.30364}
}

@Article{kim2026,
AUTHOR = {Kim, Howard and Lee, Sung-Tae and Lee, Jongwon},
TITLE = {{Evaluating the Reliability and Agreement of Rubric-Guided LLM Scoring Versus Human Grading Across Three University Courses}},
JOURNAL = {Applied Sciences},
VOLUME = {16},
YEAR = {2026},
NUMBER = {12},
ARTICLE-NUMBER = {5902},
URL = {https://www.mdpi.com/2076-3417/16/12/5902},
ISSN = {2076-3417},
DOI = {10.3390/app16125902}
}

@inproceedings{kojima2022,
author = {Kojima, Takeshi and Gu, Shixiang Shane and Reid, Machel and Matsuo, Yutaka and Iwasawa, Yusuke},
title = {{Large Language Models are Zero-Shot Reasoners}},
year = {2022},
isbn = {9781713871088},
publisher = {Curran Associates Inc.},
address = {Red Hook, NY, USA},
booktitle = {Proceedings of the 36th International Conference on Neural Information Processing Systems},
articleno = {1613},
numpages = {15},
location = {New Orleans, LA, USA},
series = {NIPS '22},
doi = {10.48550/arXiv.2205.11916}
}

@inproceedings{wei2022chain,
author = {Wei, Jason and Wang, Xuezhi and Schuurmans, Dale and Bosma, Maarten and Ichter, Brian and Xia, Fei and Chi, Ed H. and Le, Quoc V. and Zhou, Denny},
title = {{Chain-of-Thought Prompting Elicits Reasoning in Large Language Models}},
year = {2022},
isbn = {9781713871088},
publisher = {Curran Associates Inc.},
address = {Red Hook, NY, USA},
booktitle = {Proceedings of the 36th International Conference on Neural Information Processing Systems},
articleno = {1800},
numpages = {14},
location = {New Orleans, LA, USA},
doi      = {10.48550/arXiv.2201.11903},
series = {NIPS '22}
}

@inproceedings{wang2023selfconsistency,
  author    = {Wang, Xuezhi and Wei, Jason and Schuurmans, Dale and Le, Quoc V. and Chi, Ed H. and Narang, Sharan and Chowdhery, Aakanksha and Zhou, Denny},
  title     = {Self-consistency improves chain of thought reasoning in language models},
  booktitle = {International Conference on Learning Representations},
  year      = {2023},
  doi       = {10.48550/arXiv.2203.11171}
}

@inproceedings{rosa2026,
  author    = {Rosa, Daniel and Falc{\~a}o, Andreza and Lobo, Jamilla and Souza, Everton and Silva Filho, Mo{\'e}sio Wenceslau and Gasevic, Dragan and Ferreira Mello, Rafael and Rodrigues, Luiz},
  title     = {Automated assessment of handwritten math problems: A comparison of prompting strategies for open and closed-source {LLMs}},
  booktitle = {Proceedings of the 16th International Learning Analytics and Knowledge Conference (LAK '26)},
  year      = {2026},
  pages     = {127--137},
  publisher = {Association for Computing Machinery},
  address   = {New York, NY, USA},
  doi       = {10.1145/3785022.3785038}
}

@inproceedings{pei2025,
  author    = {Liew, Pei Yee and Tan, Ian K. T.},
  title     = {On automated essay grading using large language models},
  booktitle = {Proceedings of the 2024 8th International Conference on Computer Science and Artificial Intelligence (CSAI '24)},
  year      = {2025},
  pages     = {204--211},
  publisher = {Association for Computing Machinery},
  address   = {New York, NY, USA},
  doi       = {10.1145/3709026.3709030}
}

@misc{mathew2026llmsgradeessayslike,
  author        = {Mathew, Jerin George and Taher, Sumayya and Kundu, Anindita and Barbosa, Denilson},
  title         = {{LLMs} do not grade essays like humans},
  year          = {2026},
  eprint        = {2603.23714},
  archivePrefix = {arXiv},
  doi           = {10.1016/j.caeai.2026.100666},
  primaryClass  = {cs.AI}
}

@inproceedings{jared2026,
  author    = {Apillanes, Jared and Weber, Jason and Gago-Masague, Sergio and Wong-Ma, Jennifer and Yeh, Thomas Y.},
  title     = {Fighting fire with fire: {LLM}-assisted grading of handwritten {CS} assessments},
  booktitle = {Proceedings of the 57th ACM Technical Symposium on Computer Science Education V.1 (SIGCSE TS 2026)},
  year      = {2026},
  pages     = {66--72},
  publisher = {Association for Computing Machinery},
  address   = {New York, NY, USA},
  doi       = {10.1145/3770762.3772615}
}

\end{document}